\documentclass[conference]{IEEEtran}
\IEEEoverridecommandlockouts

\usepackage{microtype} %

\usepackage[T1]{fontenc}
\usepackage{graphicx}
\usepackage{caption}
\usepackage{subcaption}
\usepackage[utf8]{inputenc}
\usepackage{amsfonts, amsmath, amssymb}
\usepackage{xcolor}
\usepackage{xspace}
\usepackage{booktabs}
\usepackage{tablefootnote}
\usepackage{array}
\usepackage{float} 
\usepackage{listings}
\usepackage{courier}
\usepackage{subcaption}
\usepackage{tabularx}
\usepackage{tcolorbox}

\usepackage{pbalance}

\lstdefinelanguage{SCENIC}{
    keywords={param, VerifaiRange, behavior, try, interrupt, at, with, require, take, do, while, when, facing, distance, to, deg, relative, from, on, following, for},
    keywordstyle={\color{blue}\bfseries},
    sensitive=false, %
    morecomment=[l]{\#}, %
    showstringspaces=false,
    stepnumber=1,
} %

\usepackage{todonotes}

\usepackage[switch]{lineno}

\let\phi\varphi

\newcommand\f\varphi
\newcommand\g\psi

\newcommand{\Atwelve}{\ensuremath{\hat{A}}\textsubscript{12}\xspace}

\newcommand{\nondeterm}{\textsf{Base}\xspace}
\newcommand{\determ}{\textsf{Constrained Imp}\xspace}
\newcommand{\verydeterm}{\textsf{Constrained Imp\&Exp}\xspace}

\newcounter{resq}[section]
\newenvironment{resq}[1][]{%
\refstepcounter{resq}%
\par\medskip
 \noindent \textbf{RQ\theresq.}~\textit{#1} \rmfamily}{\medskip}
\newcommand{\thisquestion}{RQ\theresq\xspace}
\newcommand{\prevquestion}{RQ\the\numexpr\value{resq}-1\relax\xspace}

\begin{document}
\title{Taming Uncertainty in Critical Scenario Generation for Testing Automated Driving Systems}

\author{\IEEEauthorblockN{Selma Grosse, Adam Molin}
\IEEEauthorblockA{DENSO AUTOMOTIVE Deutschland GmbH, Germany}
\and
\IEEEauthorblockN{Dejan Ni\v{c}kovi\'{c}, Alessio Gambi, Cristinel Mateis}
\IEEEauthorblockA{AIT Austrian Institute of Technology GmbH, Austria}\thanks{\copyright~2025 IEEE. Personal use of this material is permitted. Permission from IEEE must be obtained for all other uses, in any current or future media, including reprinting/republishing this material for advertising or promotional purposes, creating new collective works, for resale or redistribution to servers or lists, or reuse of any copyrighted component of this work in other works. This is the accepted manuscript of a paper published in the \emph{2025 IEEE Conference on Software Testing, Verification and Validation (ICST)}. DOI: 10.1109/ICST62969.2025.10989034}}

\maketitle

\begin{abstract}
Scenario-based testing in simulation has become a cornerstone of industrial practice for systematically assessing autonomous driving systems across diverse and relevant situations. 
Generating critical scenarios 
is central to this methodology, yet it remains challenging due to the inherent uncertainties resulting from scenario parameterization.
While parameterization is essential for modeling unpredictable factors, like weather,  an excess of parameters 
hampers testing effectiveness.

To address these challenges, this paper introduces a methodology that guides testers in selecting scenario parameters and managing the associated uncertainties. Our approach integrates specification-driven and optimization-based test generation with sensitivity analysis, enabling testers to assess the impact of scenario parameters on scenario criticality.

We implemented our approach using well-established industry technologies and evaluated it in a highway case study on 
three reference search-based scenario generation methods with varying degrees of exploitativeness.
Results from our evaluation suggest that reducing the %
parameter-induced uncertainty %
can improve the ability of some testing methods to identify critical scenarios while maintaining the diversity of input parameter values.

\end{abstract}

\begin{IEEEkeywords}
Autonomous driving, Scenario-based testing
\end{IEEEkeywords}

\IEEEpeerreviewmaketitle

\section{Introduction}
\label{sec:intro}

Automated driving systems (ADS) promise to reduce traffic accidents, improve comfort and ecological footprint. Despite tremendous progress, numerous technological and safety challenges remain open, thus hindering the broad use of ADS. %

Testing ADS in critical situations is crucial to ensure safety; however, physical testing is dangerous and prohibitively expensive~\cite{kalra2016driving}.
Therefore, it is often complemented with \emph{simulation-based testing}, in which the ego-vehicle is tested in virtual environments safely and cost-effectively.

Since the PEGASUS project \cite{pegasus2019}, 
a research initiative driven by the German auto industry, \emph{scenario-based testing (SBT)} has become a popular approach for exploring the behavior of ADS in virtual environments adopted by the industry.
SBT aims at systematically exploring the scenario space to identify critical scenarios that lead to near-miss or collisions.
Critical scenario identification (CSI) is a challenging task that relies on two key ingredients: well-designed scenarios and effective methods for instantiating safety-critical test cases. 

A major support in addressing the above challenge comes from the pervasive \emph{uncertainty} inherent in SBT.
First, it allows testers to accurately model phenomena such as weather conditions or unpredictable behavior of road participants. 
Second, uncertainty can be used to increase test adequacy, thus providing a better assessment of the resilience of the ADS to unexpected situations~\cite{DBLP:journals/jss/ZhangAY19}. 
However, uncertainty may obscure the relevant features for testing, complicating the identification and interpretation of critical test cases.
Consequently, taming the sources of uncertainty during the scenario design and execution is paramount for applying SBT in practice. To the authors' knowledge, this aspect has been only marginally addressed for SBT and is the subject of this work.

This paper's contribution is an approach to analyzing the influence of sources of uncertainty on the effectiveness of search-based testing methods driven by scenario criticality with varying degrees of exploitativeness. 
The analysis distinguishes between two types of uncertainty: explicit uncertainty, controlled by the search method, and implicit uncertainty, which emerges from the underlying simulation platform. There is a third source of uncertainty resulting from the non-deterministic implementation of the simulator (e.g. CARLA), which is not considered in this work, as it is out of our control.
We experimentally assessed the impact of uncertainty on four existing strategies for searching critical scenarios based on Halton~\cite{10.1007/BF01386213} sampling, Cross-Entropy~\cite{rubinstein1999cross} sampling, and two variants (i.e., explorative and exploitative) of the surrogate-based optimization technique GLIS~\cite{Bem20}.
The effectiveness of the critical scenario identification method is measured by the number and diversity of the identified critical scenarios,
while the sources of uncertainty are analyzed with respect to their influence on criticality via a sensitivity analysis.
Our analysis indicates that exploitative search methods' effectiveness decreases when exposed to implicit uncertainty. In contrast, explorative methods are robust against this type of uncertainty and can even benefit from it.
The analysis further reveals that in a restricted search space, in which implicit uncertainty is removed, limiting the number of influence factors in the scenario search can considerably degrade the performance of the exploitative algorithm, even if the omitted influence factors had a low impact on criticality according to our sensitivity analysis.
These results suggest that although exploitative methods are generally more effective than explorative methods, selecting the sources of uncertainty must be carefully carried out for exploitative search algorithms to reach their full potential.

The remainder of this paper is organized as follows. 
Section~\ref{sec:background} introduces background in SBT and sensitivity analysis.
Section~\ref{sec:approach} describes our approach to tame uncertainty leveraging sensitivity analysis.
Section~\ref{sec:results} presents the empirical study and discusses the achieved results, while Section~\ref{sec:related} presents related work. Section~\ref{sec:conclusion} concludes the paper.

\begin{figure*}[tp]
    \centering
    \includegraphics[width=0.8\linewidth]{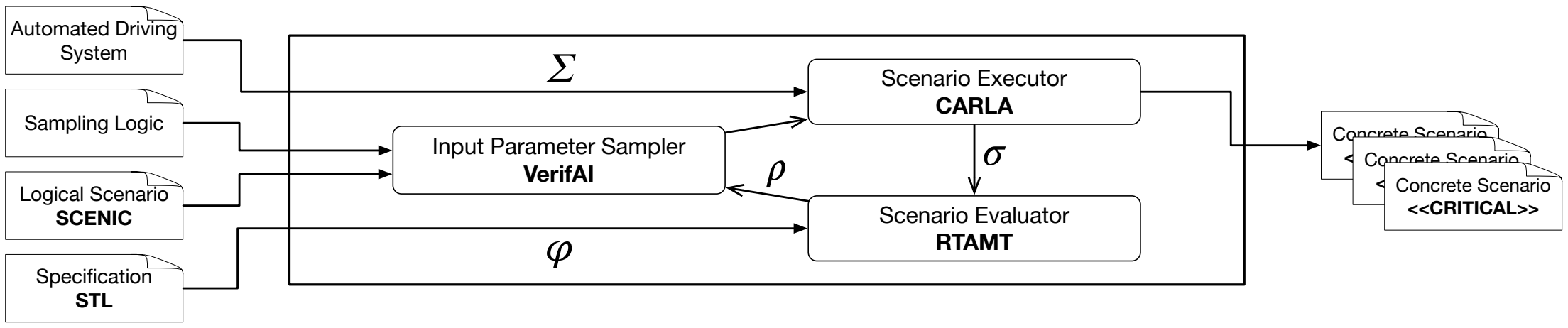}
    \caption{The reference SBT falsification framework.}
    \label{fig:csi_framework}
\end{figure*}

\section{Background}
\label{sec:background}
This section introduces background concepts 
for scenario-based testing and critical scenario identification. 

\subsection{Scenario Abstraction Levels}
Menzel et al.~\cite{menzel2018} and Neurohr et al.~\cite{DBLP:journals/access/NeurohrWBBEG21} introduce four scenario abstraction levels:~\emph{functional},~\emph{abstract},~\emph{logical}, and~\emph{concrete} scenarios.
Functional scenarios describe the environment and the behaviors of different agents using natural language.
Abstract scenarios formalize functional scenarios declaratively and focus on causal relations between agents.
Logical scenarios further parameterize abstract scenarios by specifying relevant input parameters and their valid ranges. 
Finally, concrete scenarios are created by assigning specific values to input parameters defined in logical scenarios, thus enabling their execution in driving simulations. 

Our work focuses on logical scenarios and how to sample the parameters they specify to identify critical concrete scenarios, a process known as \emph{falsification}~\cite{verifai-cav19}.
We refer to the open-source SBT falsification framework by Molin et al.~\cite{molin2023} (see Fig.~\ref{fig:csi_framework}) to illustrate our approach.

\subsection{A Reference SBT Falsification Framework}
Given an automated driving system under test ($S$), a logical scenario, and the specification of the ADS's intended behavior ($\phi$), falsification aims to identify combinations of parameter values, i.e., concrete scenarios, that cause $S$ to violate $\phi$ when executed in simulation.
A common approach to solve the falsification problem is to pose it as a global non-linear minimization problem~\cite{dreossi2019verifai}:
\begin{equation}
\sigma^{*} = \arg \min_{\sigma \in \mathcal{L}(S)} \mathcal{D}_\varphi(\sigma).
\end{equation}
where $\mathcal{D}_\varphi(\sigma)$ is the  \emph{robustness} value~\cite{abbas2013} ($\rho$ in Fig.~\ref{fig:csi_framework}) that quantifies the degree to which the system behavior observed during simulation ($\sigma$) satisfies (positive values) or violates (negative values) the specification ($\phi$).
Consequently, falsification seeks to find input parameters that result in negative $\phi$ values.

Molin et al.'s framework implements falsification using open-source tools and technologies. Specifically, it takes as input (i) logical scenarios written in the Scenic~\cite{fremont2019scenic} probabilistic domain-specific language (see an example in Listing~\ref{code:nondet}) and (ii) a formal specification ($\phi$) in Signal Temporal Logic (STL)~\cite{DBLP:conf/formats/MalerN04}.
Next, the framework uses VerifAI~\cite{dreossi2019verifai}, a library for automated system verification, 
to sample the input parameters guided by a user-configured sampling logic (see Sect.~\ref{sec:samplers}).
Notably, Scenic allows the definition of constant value parameters, whose value is predefined, and \emph{explicit} parameters, whose value is controlled by the falsification framework (\texttt{VerifaiRange}). All the other \emph{implicit} parameters needed to generate concrete scenarios are randomly selected at execution time.
Then, the framework simulates the concrete scenarios using CARLA~\cite{Dosovitskiy17}, a state-of-the-art driving simulator, and evaluates the achieved robustness using RTAMT~\cite{nivckovic2020rtamt}, a monitoring library for STL.
Finally, VerifAI uses the robustness value to drive the scenario generation towards (more) critical scenarios.
For reference, CARLA requires more than $60$ parameters to instantiate the basic scenarios described in Listing~\ref{code:nondet}. Among those parameters, four are constant, and seven are under the control of VerifAI; therefore, the resulting concrete scenarios are influenced by several implicit parameters. We aim to understand how such uncertainty affects falsification ability to generate critical scenarios and how we can tame it.

\subsection{Samplers}
\label{sec:samplers}
We argue that the uncertainty might affect falsification differently depending on which sampling logic is used. Therefore, our study considers representative sampling methods, namely Halton, Cross-Entropy, and GLIS, with different explorative and exploitative capabilities. We briefly describe these methods here to make the paper self-contained.

The \emph{Halton} sampler is based on the Halton quasi-random sequences, which provide a quick and even coverage of the input space.
This sampler is \emph{passive}, i.e., the evaluation of previous samples does not affect the generation of the next samples. Usually, Halton sampling performs better than uniform random sampling~\cite{dreossi2019verifai}.
The \emph{Cross-Entropy} (CE) sampler is a Monte Carlo method for importance sampling and optimization.
This sampler is \emph{active}, i.e., previous sample evaluations inform the next sample's generation.
The CE sampling algorithm can be applied to continuous and combinatorial problems and admits static and noisy objective functions.

The GLIS (Global optimization via inverse distance weighting and surrogate radial basis functions) sampler~\cite{bemporad2020} is also an active sampler.
This sampler works by initially sampling the input space using a quasi-random sampler (i.e., \emph{Latin Hypercube Sampling (LHS)}) and using active learning to identify the next samples.
Active learning is achieved by (re)training a weighted sum of~\emph{Radial Basis Functions (RBFs)} and can be configured to favor exploration over exploitation and \emph{vice-versa}~\cite{bemporad2020}.

\begin{figure*}[t]
    \centering
    \includegraphics[width=0.9\linewidth]{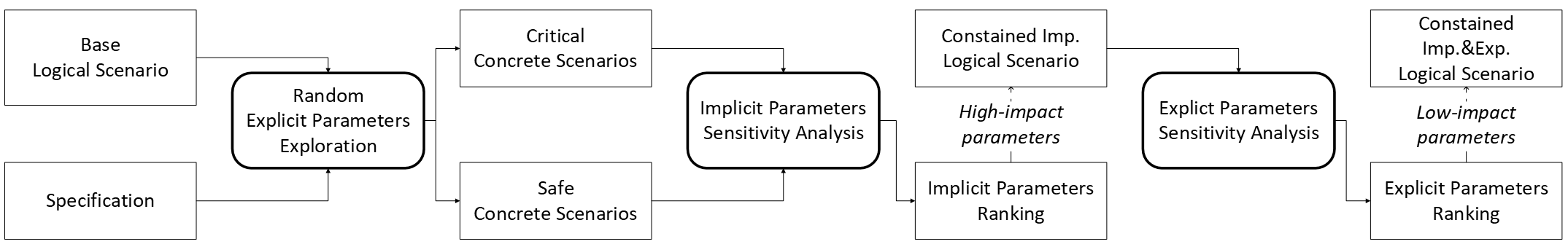}
    \caption{Overview of the Sensitivity-based Uncertainty Taming Approach }
    \label{fig:overview}
\end{figure*}

\subsection{Information Gain}
\label{sec:ig}

Our sensitivity analysis relies on the \emph{Information Gain (IG)}~\cite{quinlan1986induction} to identify the most influencing parameters w.r.t. the scenario criticality measure.
IG aims to select the best split for decision trees \cite{quinlan1986induction} and is commonly used for feature selection in machine learning because it captures (possibly) nonlinear relationships between the input (e.g., scenario parameters) and the target variable (e.g., scenario robustness).
Intuitively, features with higher IG impact the target variables more; therefore, they should be included as explicit parameters to enable falsification to explore the scenario space effectively; otherwise, their effect should be minimized to avoid confounding the CSI process.

Computing the IG of categorical input variable $X$ w.r.t. a categorical target variable $Y$ for a given dataset is measured as the maximum reduction in uncertainty or entropy when the dataset is split based on $X$:
\begin{equation} \label{eq:ig_cat}
IG(X) = \max_{x \in Vals(X)} [H(Y) - H(Y \; | \; X=x)]
\end{equation}
where $Vals(X)$ are the possible values of $X$ and $H(Y)$ and $H(Y| X=x)$ the entropies of the target variable before and after the split according to the value $x$ of $X$, respectively.
When $X$ and $Y$ are continuous, instead, IG is defined as:
\begin{equation} \label{eq:ig}
IG(X) = \iint p(x,y) \cdot log\left(\frac{p(x,y)}{p(x) \cdot p(y)}\right) \, dxdy
\end{equation}
where $p(x,y)$ is the joint probability distribution of $X$ and $Y$, while $p(x)$ and $p(y)$ are the marginal distributions of $X$ and $Y$. 
Solving Eq.~\ref{eq:ig} requires approximation and advanced statistical techniques such as variance-based methods~\cite{kitts1997regression}, IG estimators based on binnings~\cite{fraser1986independent,darbellay1999estimation,grassberger1988finite}, and kernel density estimators~\cite{moon1995estimation,steuer2002mutual}.
In this work, instead, we rely on entropy estimation from k-nearest neighbors distances~\cite{kraskov2004estimating} that estimate the $IG(X)$ from a given dataset using k-nearest neighbors distances between the data points 
and does not require to know the distributions $p(x,y)$, $p(x)$, and $p(y)$.
Additionally, this method can be extended to the case of categorical $X$ and continuous $Y$~\cite{ross2014mutual}.

\section{Sensitivity-based Uncertainty Taming for CSI}
\label{sec:approach}
This section presents our approach to assessing and controlling uncertainty caused by implicit and explicit parameters in critical scenario identification.
We illustrate our approach on a highway cut-out logical scenario (see Fig.~\ref{fig:cut_out}) developed in the context of Molin et al.'s framework (see Sect.~\ref{sec:background}).

\subsection{Approach Overview}

We propose a three-step approach to reason about uncertainties 
in critical scenario identification 
(see Fig.~\ref{fig:overview}):

\noindent\textbf{Step I}.
Given a \nondeterm logical scenario and a specification to identify critical scenarios, %
we perform a random input space exploration using the quasi-random sampler Halton (see Sect.~\ref{sec:background}). Since the \nondeterm scenario encodes the input parameters domain experts deem relevant to identify critical scenarios, this step corresponds to exploring the explicit parameters space. This initial exploration generates concrete scenarios, some of which violate the specification, i.e., are critical.

\noindent\textbf{Step II}.
We use the generated scenarios and the associated criticality values to perform the IG-based sensitivity analysis introduced in Section~\ref{sec:ig}. In this step, we focus on implicit parameters and use the sensitivity analysis to identify the high-impact parameters, i.e., the implicit parameters that greatly impact scenario criticality.
These high-impact parameters can considerably influence the criticality of the scenarios but are not under the SBT falsification control (i.e., they are randomly varied during SBT). Therefore, we set them to a constant value to limit their uncertainty. In doing so, we obtain a more deterministic version \determ of the original logical scenario.

\noindent\textbf{Step III}. In Step~II, we identified the main sources of uncertainty due to uncontrolled parameters; however, the uncertainty related to explicit parameters remains. In particular, with too many explicit parameters to control,
the SBT falsification might struggle to find critical scenarios due to the dimensionality curse. Therefore, in this last step, we use our sensitivity analysis to identify low-impact explicit parameters, i.e., those parameters under control of the SBT that contribute to scenario criticality only marginally. 
By fixing their value, we reduce the problem's dimensionality, now encoded in the \verydeterm logical scenario, and potentially increase critical scenario search effectiveness.

We acknowledge that the constant value chosen for the high-impact implicit and low-impact explicit parameters may affect the SBT falsification ability to find critical scenarios effectively, e.g., by biasing the search or over-constraining the problem. However, without strong evidence supporting this intuition and no guidelines on selecting values, we decided to set those parameters to ``reasonable'' default values. For instance, we set the dimensions of the parked vehicle to those of an average midsize car and fixed its heading angle to zero.
Investigating how to select values for implicit and explicit parameters suitably is part of our future research agenda.

\subsection{Taming the Uncertainties of the Highway Cut-out Scenario} 

\subsubsection{Logical Scenario}

\begin{figure}[tp]
    \centering 
    \begin{subfigure}{\columnwidth}
        \includegraphics[width=\columnwidth]{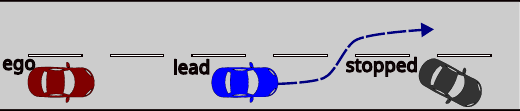}  %
        \caption{The lead vehicle performs a cut-out maneuver to avoid the parked vehicle; in turn, the ego vehicle needs to brake or change lanes.}
        \label{fig:cut_out_sketch}
    \end{subfigure}
    \begin{subfigure}{\columnwidth}
        \includegraphics[width=\columnwidth]{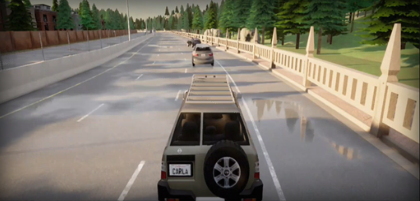}  %
        \caption{Scenario example in CARLA simulation environment.}
        \label{fig:cut_out_carla}
    \end{subfigure}
    \caption{Cut-out highway scenario.}
    \label{fig:cut_out}
\end{figure}

In this section, we exemplify our approach over the exemplary highway cut-out scenario depicted in Fig.~\ref{fig:cut_out} and described in Listing~\ref{code:nondet} using Scenic.
The scenario involves three vehicles, \texttt{ego}, \texttt{lead}, and \texttt{stopped}, driving on the right lane of a highway. \texttt{Ego} (in red) follows the \texttt{lead} (in blue), while the parked vehicle \texttt{stopped} (in gray) is in front of them, blocking the lane.
To avoid colliding with \texttt{stopped}, both \texttt{ego} and \texttt{lead} need to change lanes.
This scenario aims to test \texttt{ego}'s ability to avoid the partially obstructed parked vehicle while following \texttt{lead} that suddenly ``cuts out.''%

Listing~\ref{code:nondet} reports the \nondeterm variant of the logical scenario and lists the explicit parameters that our industrial collaborator identified based on the UNECE regulation~\cite{united2020alks} for deceleration and cut-out scenarios along with appropriate value ranges. The other input parameters are either constant (e.g., \texttt{EGO\_SPEED}) or implicit; implicit parameters are evaluated randomly during SBT falsification.

Explicit parameters are declared using the \texttt{\textbf{VerifaiRange}} keyword and include distances between the vehicles 
(i.e., \texttt{EGO\_LEAD\_INIT\_DIST} and \texttt{LEAD\_PARKED\_INIT\_DIST}),
safety distances (i.e., \texttt{LEAD\_SAFETY\_DIST} and \texttt{EGO\_SAFETY\_DIST}), and variables defining \texttt{lead}'s driving behavior (i.e., 
\texttt{LEAD\_SPEED}, \texttt{LEAD\_BRAKE\_STRENGTH} and \texttt{LEAD\_BRAKE\_DURATION}).
Examples of implicit parameters are \texttt{parkedHeadingAngle}, the orientation of the parked vehicle relative to the road direction, and \texttt{initLaneSec}, the road segment where the scenario will be executed.

\begin{lstlisting}[float, language=SCENIC, frame=single, caption=\nondeterm highway cut-out logical scenario in SCENIC, label=code:nondet, captionpos=b]
...
# Explicit variables
EGO_LEAD_INIT_DIST = VerifaiRange(-20, -10)
LEAD_PARKED_INIT_DIST = VerifaiRange(-25, -12)
LEAD_SAFETY_DIST = VerifaiRange(13, 30)
EGO_SAFETY_DIST = VerifaiRange(20, 30)
LEAD_SPEED = VerifaiRange(5, 10)
LEAD_BRAKE_STRENGTH = VerifaiRange(0.6, 0.9)
LEAD_BRAKE_DURATION = VerifaiRange(8, 12)
# Constants
EGO_SPEED = 7
EGO_BRAKE_STRENGTH = 0.7
EGO_BRAKE_DURATION = 12
EGO_VISIBLE_DIST = 30
...
behavior DecelerateBehavior(brake):
  take SetBrakeAction(brake)

behavior AvoidParkedCar(agent, speed, safe_distance):
  laneSec = agent.laneSection.laneToLeft
  do LaneChangeBehavior(laneSectionToSwitch=laneSec, target_speed=speed)	
  do FollowLaneBehavior(speed) until (distance from agent to parked) > safe_distance
  
  laneSec = agent.laneSection.laneToRight
  do LaneChangeBehavior(laneSectionToSwitch=laneSec, target_speed=speed)
  do FollowLaneBehavior(speed)
 
behavior LeadBehavior(speed, safe_distance, brake, brake_duration):
  try:
    do FollowLaneBehavior(speed)
  
  interrupt when (distance from lead to parked) < safe_distance:
    i = 0
    while i < brake_duration:
      i = i + 1
      do DecelerateBehavior(brake)
    do AvoidParkedCar(lead, speed, safe_distance)

behavior EgoBehavior(speed, safe_distance, brake, brake_duration):
  try:
    do FollowLaneBehavior(speed)

  interrupt when (distance to parked) < safe_distance:
    i = 0
    while i < brake_duration:
      i = i + 1
      do DecelerateBehavior(brake)
    do AvoidParkedCar(ego, speed, safe_distance)
  
  interrupt when (distance to lead) < safe_distance:
    do DecelerateBehavior(brake)
    
parkedHeadingAngle = Uniform(-1,1)*Range(10,20) deg

parked = Car on initLaneSec.centerline,
  facing parkedHeadingAngle relative to roadDirection,
  with requireVisible False,

lead = Car following roadDirection from parked for LEAD_PARKED_INIT_DIST,
  with behavior LeadBehavior(LEAD_SPEED, LEAD_SAFETY_DIST, 
  LEAD_BRAKE_STRENGTH, LEAD_BRAKE_DURATION),
  with occluding True,
		
ego = Car following roadDirection from lead for EGO_LEAD_INIT_DIST,
  with behavior EgoBehavior(EGO_SPEED, EGO_SAFETY_DIST, 
  EGO_BRAKE_STRENGTH, EGO_BRAKE_DURATION),
  with visibleDistance EGO_VISIBLE_DIST,
\end{lstlisting}

\texttt{Ego} and \texttt{lead} drive by implementing sequences of driving maneuvers (e.g. lane following, lane change to the left/right) using the built-in Scenic PID controllers.

\subsubsection{Criticality Specification} 
\label{sec:criticality}
We adopt the widely used Responsibility-Sensitive Safety (RSS)~\cite{shalev2017} as our criticality specification.
RSS specifies the longitudinal and lateral distances that the ego vehicle must maintain from other traffic participants to guarantee the absence of collisions and was formalized in temporal logic by Arechiga~\cite{Arechiga2019} and Hekmatnejad et al.~\cite{hekmatnejad2019}.
We adapted Arechiga's original RSS specification in STL to include the \texttt{ego} and \texttt{lead}'s safety distances.

Given a vehicle $c$, $a_{c}$ and $v_{c}$ identify its acceleration, and velocity, whereas  
$\mathfrak{A}_{c}$, %
$\mathfrak{B}_{c}$, and %
$\mathfrak{b}_{c}$ %
identify its maximum acceleration and maximum and minimum braking. %
Superscripts $(\cdot)^{\text{lon}}$ and $(\cdot)^{\text{lat}}$ refer to longitudinal and lateral variables. %

The longitudinal safety distance $d^{\text{lon}}_{\text{safe}}(c, c')$ between a vehicle $c$ and the vehicle $c'$ in front of it is calculated to ensure that a collision is avoided as long as $c$ is sufficiently far away from $c'$. Formally, $d^{\text{lon}}_{\text{safe}}(c, c')$ is defined as follows:

\begin{equation*}
    d^{\text{lon}}_{\text{safe}}(c, c') = 
    v_{c}^{\text{lon}} \tau_{c} + \frac{\mathfrak{A}_{c}^{\text{lon}}\tau_{c}^2}{2} + \frac{(v_{c}^{\text{lon}} + \mathfrak{A}_{c}^{\text{lon}}  \tau_{c} )^2}{2 \mathfrak{b}_{c}^{\text{lon}} } - \frac{{v_{c'}^{\text{lon}}}^2}{2 \ \mathfrak{B}_{c}^{\text{lon}}}
\end{equation*} 
where $\tau_{c}$ is the reaction time of vehicle $c$.

Assuming that $c$ is on the left of $c'$, the safe lateral distance between the right side of $c$ and the left side of $c'$ is:

\begin{equation*}
    d^{\text{lat}}_{\text{safe}}(c, c') =
    \mu +
    \frac{v_c^{\text{lat}} + v_{c, \tau}^{\text{lat}}}{2} \tau_{c} +
    \frac{{v_{c, \tau}^{\text{lat}}}^{2}}{2 \mathfrak{b}_{c}^{\text{lat}}} -
    \frac{v_{c'}^{\text{lat}} - v_{c, \tau}^{\text{lat}}}{2} \tau_{c} 
    + \frac{{v_{c', \tau}^{\text{lat}}}^{2}}{2 \mathfrak{b}_{c'}^{\text{lat}}} 
\end{equation*}
where
$\mu$ is a safety margin,
$v_{c,\tau}^{\text{lat}} := v_c^{\text{lat}} + \mathfrak{A}_{c}^{\text{lat}} \tau_{c}$,
and \mbox{$v_{c',\tau}^{\text{lat}} := v_{c'} - \mathfrak{A}_{c}^{\text{lat}} \tau_{c}$}.

We define the safety property $\mathcal{S}(c, c')$ between the vehicles $c$ and $c'$ as a disjunction of the longitudinal and lateral safety:

\begin{equation} \label{eq:stl_rss}
\resizebox{0.9\columnwidth}{!}{%
$
\mathcal{S}(c, c') = d^{\text{lon}}(c, c') \geq d^{\text{lon}}_{\text{safe}}(c,c') \vee \; d^{\text{lat}}(c, c') \geq d^{\text{lat}}_{\text{safe}}(c, c')
$
}
\end{equation}

For completeness, we report in Table~\ref{tbl:rss} the values of the RSS parameters we used during our testing.

\begin{table}[h!]
\caption{RSS parameters.}
\label{tbl:rss}
\centering
\resizebox{0.8\columnwidth}{!}{%
 \begin{tabular}{|c|c|c|c|c|c|c|} 
 \hline
$\tau_{c}$ & 
$\mathfrak{A}_{c}^{\text{lon}}$ &
$\mathfrak{B}_{c}^{\text{lon}}$ &
$\mathfrak{b}_{c}^{\text{lon}}$ & 
$\mu$ & 
$\mathfrak{A}_{c}^{\text{lat}}$ &
$\mathfrak{b}_{c}^{\text{lat}}$ \\[5pt]
\hline
0.1 & 5 & 8 & 6 & 0.1 & 1.5 & 4  \\[5pt]
\hline
 \end{tabular}
 }
\end{table}

\begin{figure*}[tbh]
\centering
\includegraphics[width=0.8\textwidth]{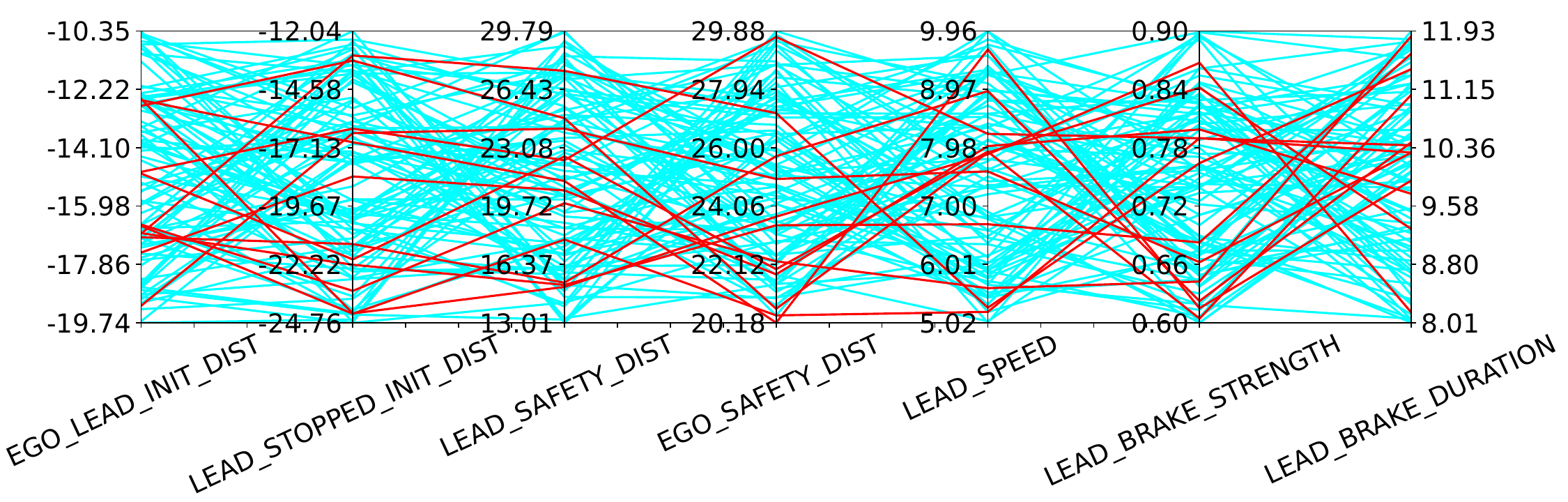}
\caption{Results from Halton sampling of the \nondeterm scenario.
Red plots identify critical scenarios.}
\label{fig:halton}
\end{figure*}

\subsubsection{Sampling Concrete Scenarios}
As described previously, the first step of our approach is to generate concrete scenarios by sampling the input space using Halton.
This passive approach to parameter exploration gives us a first impression of how hard it is to identify critical scenarios and where they could lie in the parameter space.

Fig.~\ref{fig:halton} shows the results of Halton sampling applied to the \nondeterm variant of the logical scenario. 
The visualization of the results is done using the parallel coordinates technique~\cite{inselberg1990parallel,heinrich2013state} that represents high-dimensional data (e.g., our seven-dimensional logical scenario definition) as interconnected y-axes.
Inspecting the plot, we observe $12$ out of $100$ violations of the RSS criticality (in red). However, we cannot easily identify parameter combinations that are more likely to lead to critical scenarios.

\begin{figure*} [t]
\centering
\includegraphics[width=0.7\textwidth]{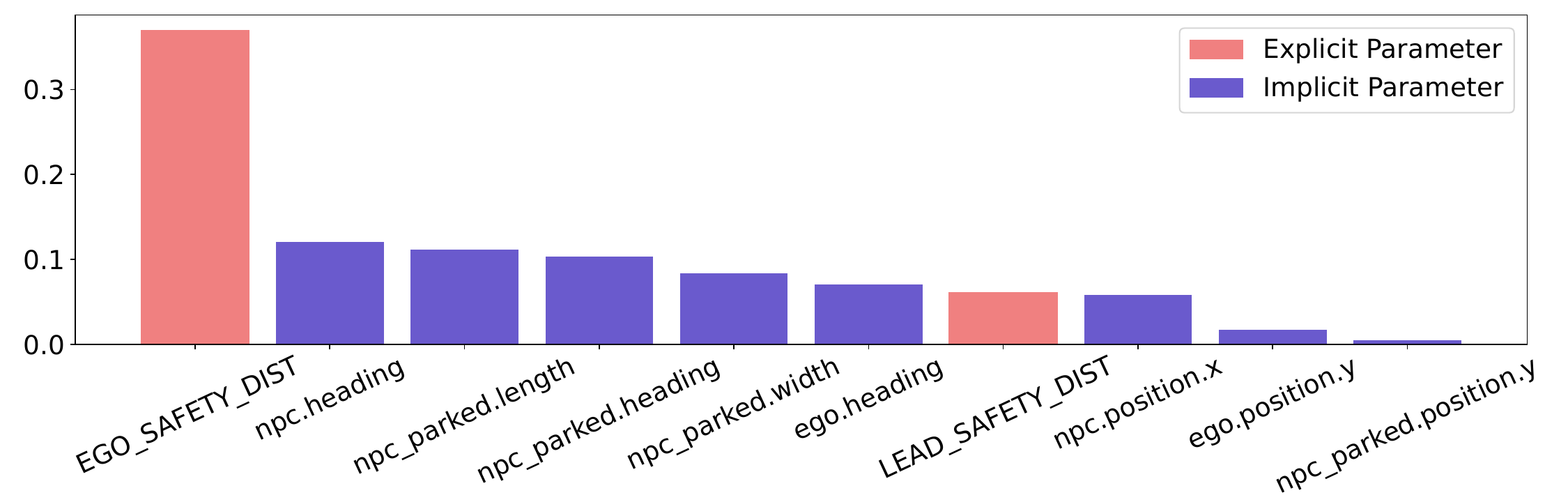}
\caption{Sensitivity analysis w.r.t. the \nondeterm scenario.}
\label{fig:san}
\end{figure*}

\subsubsection{Implicit Parameters Sensitivity Analysis} \label{sec:sensitivity_analysis}

Several sources of uncertainty might affect the critical scenario identification, including randomly assigned implicit parameters and explicit parameters explored by the SBT falsification.
Although many implicit parameters do not appear in the Scenic scenario description, they can influence the simulation results.
Therefore, we perform a sensitivity analysis to identify the main sources of uncertainty they induce and possibly mitigate their negative effects on the effectiveness of critical scenario identification.

The sensitivity analysis allows us to identify the implicit parameters that most influence the RSS criticality of the concrete scenarios and relies on the Information Gain criterion to provide a quantitative measure of each parameter's relevance.
In other words, we use Information Gain to rank the implicit parameters and determine which ones most likely lead to changes in RSS criticality when varied.   

Fig.~\ref{fig:san} shows the sensitivity analysis results applied to both the explicit and implicit parameters of the \nondeterm scenario and reports the ten parameters with the highest impact on the RSS criticality. %
From the plot, we observe that only two of those ten parameters are explicit parameters (in red), suggesting that the impact of implicit parameters is remarkable (see Fig.~\ref{fig:glis-comparison}).

\begin{lstlisting}[language=SCENIC, frame=single, caption=\determ variant of the logical scenario, label=code:determ, captionpos=b]
...
# all the explicit variables and the constants from the original scenario remained unchanged
...
EGO_MODEL = "vehicle.audi.tt"
NPC_MODEL = "vehicle.toyota.prius"
PARKED_MODEL = "vehicle.audi.tt"

# the definition of the behaviors of the lead and the ego vehicles remain unchanged
...
parked = Car on initLaneSec.centerline,
        # random vehicle orientation removed
        with requireVisible False,
	with blueprint PARKED_MODEL,

lead = Car following roadDirection from parked for LEAD_STOPPED_INIT_DIST,
        with behavior LeadBehavior(LEAD_SPEED, LEAD_SAFETY_DIST, LEAD_BRAKE_STRENGTH, LEAD_BRAKE_DURATION),
	with occluding True,
	with blueprint NPC_MODEL,

ego = Car following roadDirection from lead for EGO_LEAD_INIT_DIST,
	with behavior EgoBehavior(EGO_SPEED, EGO_SAFETY_DIST, EGO_BRAKE_STRENGTH, EGO_BRAKE_DURATION),
	with visibleDistance EGO_VISIBLE_DIST,
	with blueprint EGO_MODEL,
...
\end{lstlisting}

\subsubsection{Deterministic Logical Scenario Configuration}
To reduce the uncertainty stemming from implicit parameters, we fix the values of the most impacting implicit parameters identified by the sensitivity analysis.
In particular, we fix \texttt{lead} and \texttt{stopped}'s orientation to be the same as the road (npc\_heading and npc\_parked\_heading in Fig.~\ref{fig:san}), and \texttt{stopped}'s dimensions (npc\_parked\_length and npc\_parked\_width in Fig.~\ref{fig:san}) by selecting a predefined vehicle model.
Consequently, we update the logical scenario from Listing~\ref{code:nondet}, thus obtaining the \determ variant of the logical scenario in Scenic (see~Listing~\ref{code:determ}).
Furthermore, since we are not interested in how vehicle models
affect scenario criticality, we also fix the other vehicles' models. 

\begin{figure*}[t]
  \centering
    \begin{subfigure}[t]{0.8\textwidth}
        \centering
        \includegraphics[width=\textwidth]{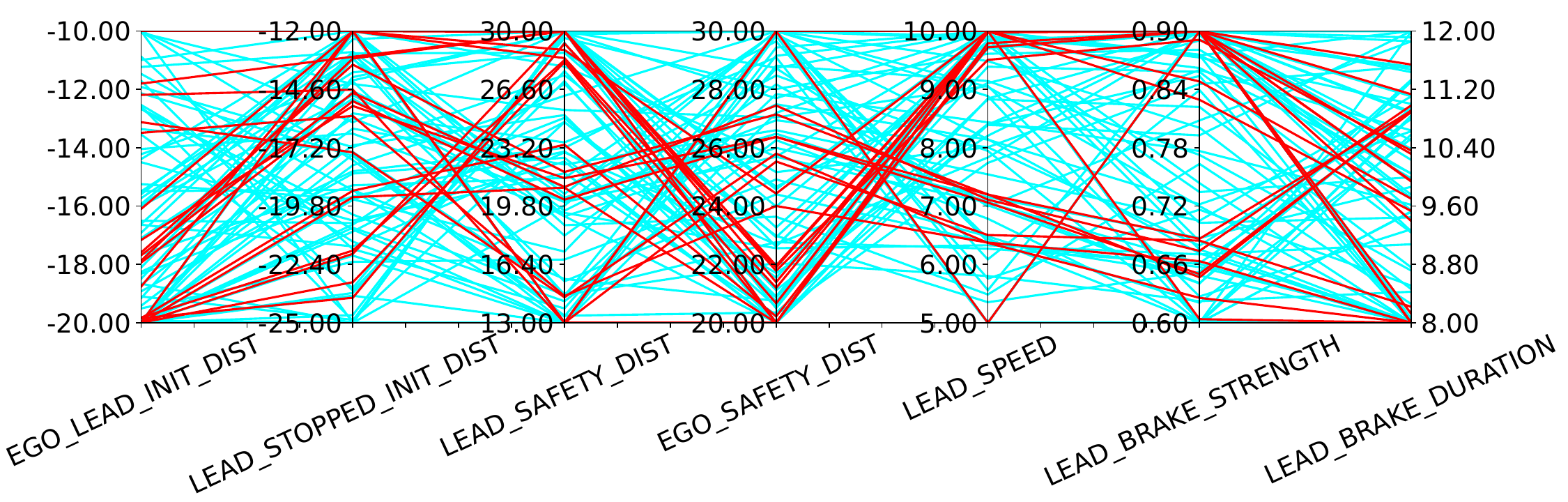}%
        \label{fig:glis-nondet}%
    \end{subfigure}\hfill
    \begin{subfigure}[t]{0.79\textwidth}
        \centering
        \includegraphics[width=\textwidth]{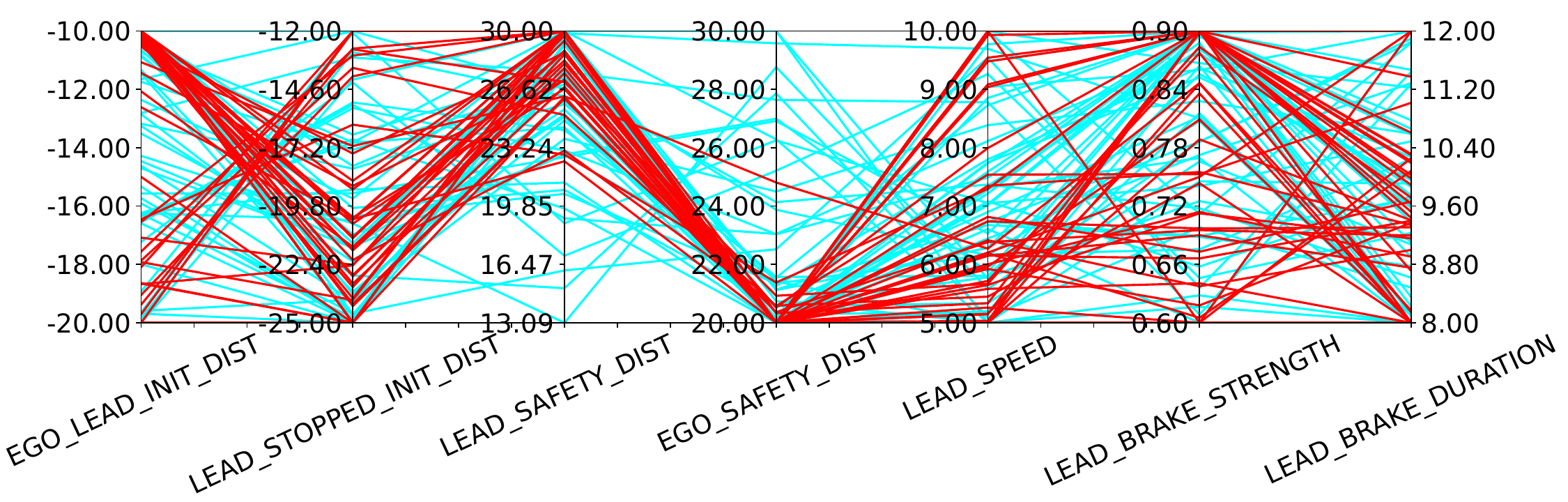}%
        \label{fig:glis}%
    \end{subfigure}
  \caption{Comparison of GLIS exploitative sampling's results for the \nondeterm (Left) and \determ (Right) variants.}
  \label{fig:glis-comparison}
\end{figure*}

To illustrate the effects of fixing the implicit parameters on the ability of SBT falsification to find critical scenarios, we executed Molin et al.'s framework using GLIS on the \nondeterm and \determ variants.
We configure GLIS to promote exploitation over exploration to check whether it can identify specific parameter combinations that lead to the identification of critical scenarios.

Fig.~\ref{fig:glis-comparison} reports the results achieved by GLIS on the two scenario variants.
By visually comparing the two plots, we can observe that GLIS identified more critical scenarios after we fixed the implicit parameters (right plot). Additionally, it also found critical scenarios showing more noticeable trends in the distribution of 
the explicit parameters.
These observations suggest that fixing the highly impacting implicit parameters improved SBT falsification effectiveness.

\begin{figure*}[t]
\centering
\includegraphics[width=0.8\textwidth]{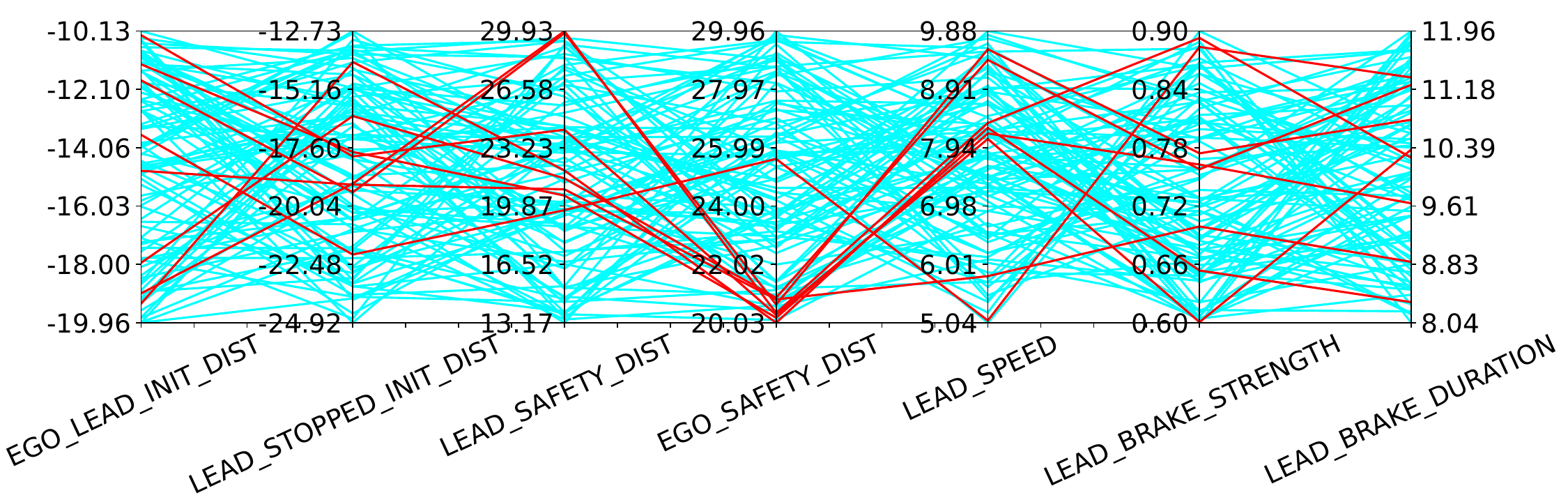}
\caption{
Results from Halton sampling of the \determ scenario.
Red plots identify critical scenarios.}
\label{fig:halton-det}
\end{figure*}

\subsubsection{Explicit Parameters Sensitivity Analysis}
As the last step, we conducted a similar sensitivity analysis on the explicit parameters, i.e., we sampled \determ using Halton and used the Information Gain to rank the explicit parameters.
By identifying and removing explicit parameters that contribute to criticality only marginally, we aim to improve the effectiveness of SBT falsification further.
Additionally, we believe the results of this sensitivity analysis might be useful for testers and domain experts who could double-check the importance of the selected explicit parameters.

\begin{figure*} [t]
\centering
\includegraphics[width=0.8\textwidth]{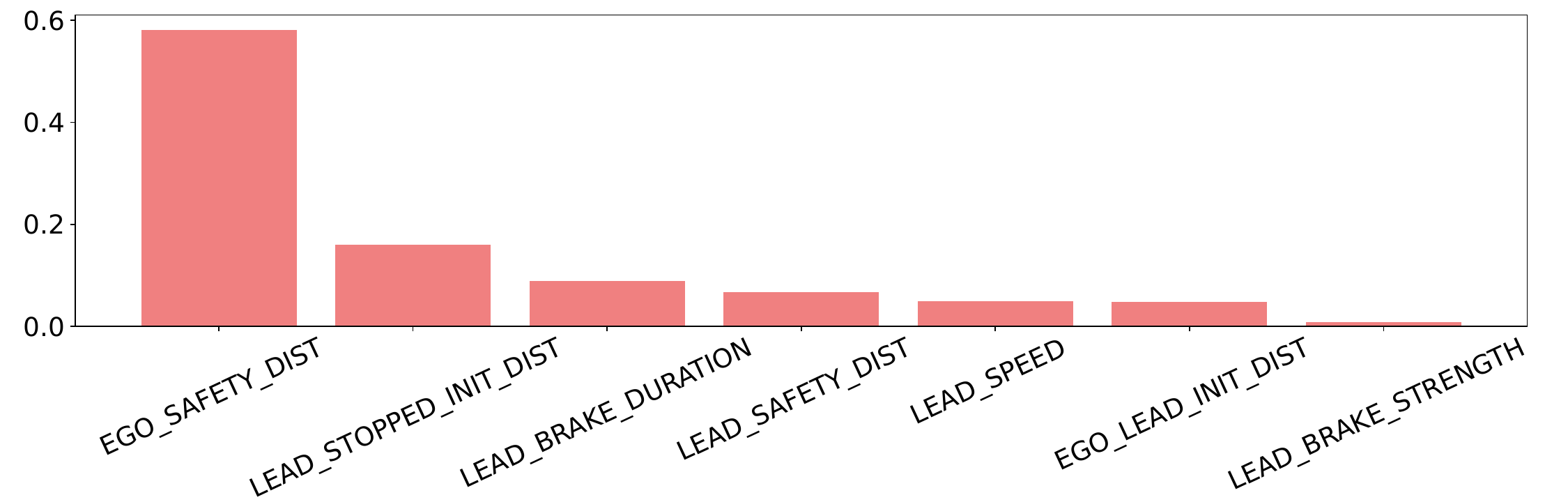}
\caption{Sensitivity analysis on explicit parameters applied to the samples generated from the \determ scenario.}
\label{fig:saex}
\end{figure*}

Fig.~\ref{fig:saex} reports the sensitivity analysis results of the explicit parameters.
From the plot, we can identify five explicit parameters with negligible effects on RSS criticality. This result, in turn, lets us constrain the search space that the SBT falsification has to explore by fixing the values of such low-impact explicit parameters. 
Consequently, we update \determ and reduce the number of explicit parameters from seven down to two (i.e., \texttt{EGO\_LEAD\_INIT\_DIST} and \texttt{LEAD\_SAFETY\_DIST}), thus obtaining the \verydeterm variant of the logical scenario (see Listing~\ref{code:verydeterm}).

We run exploitative GLIS again on the \verydeterm scenario to check whether reducing the explicit parameter space further helps the sampler find more critical scenarios. However, it turns out this is not the case, indicating that the \verydeterm might be overly constrained.

\begin{lstlisting}[float, language=SCENIC, frame=single,caption=\verydeterm variant of the logical scenario, label=code:verydeterm, captionpos=b]
...
# Explicit variables
EGO_LEAD_INIT_DIST = VerifaiRange(-20, -10)
LEAD_PARKED_INIT_DIST = -18
LEAD_SAFETY_DIST = VerifaiRange(13, 30)
EGO_SAFETY_DIST = 25
LEAD_SPEED = 7
LEAD_BRAKE_STRENGTH = 0.75
LEAD_BRAKE_DURATION = 10
...
\end{lstlisting}

\subsubsection{Summary} We introduced an approach for identifying and controlling uncertainties in autonomous driving simulation that result from implicit and explicit parameters in scenarios. 
We illustrated this approach in an exemplary scenario using the GLIS sampler in its exploitative configuration as a reference instance of the SBT falsification approach.
We obtained mixed results: reducing the uncertainty related to scenario parameters was beneficial to SBT falsification but only up to some point. After this point, further reducing the uncertainty hampered the effectiveness of critical scenario identification.
To shed more light on this problem, we investigated the impact of our approach on various instantiations of the SBT falsification. The next section reports on our experimental settings and the results we achieved.

\section{Experimental Evaluation} 
\label{sec:results}

\newcommand{\rqOne}{How does fixing highly impacting implicit parameters affect critical scenario identification?\xspace}

\newcommand{\rqTwo}{How does fixing lowly impacting explicit parameters affect critical scenario identification?\xspace}

We aim to quantitatively assess the impact of reducing uncertainty and complexity of critical scenario identification by fixing implicit and explicit parameters. Hence, we seek answers to the following research questions:

\begin{resq}[\rqOne]
The scenario generation algorithms at the core of SBT falsification do not control implicit parameters.
Some of these parameters may affect the SBT falsification's ability to identify critical scenarios effectively and efficiently.
Therefore, we seek to understand whether and how reducing the uncertainty caused by implicit parameters impacts (1) the critical scenario identification effectiveness and (2) the variability of the input parameters that result in the generation of the critical scenarios.

\textbf{Metrics:} We assess the effectiveness of the sampling algorithm as the ratio of the number of critical scenarios identified over the total number of generated concrete scenarios.
Instead, we assess the input parameter variability achieved while generating critical scenarios using a normalized variant of Shannon's diversity index~\cite{magurran2003measuring}.
Shannon's diversity index is a measure that quantifies the diversity of elements within a dataset. We calculate the normalized variant of the Shannon's Diversity Index $J$ as follows:
$ J = ( - \sum_{i=1}^{|C|} p(x_i) \ln(p(x_i)) ) / \ln(|C|) $,
where $|C|$ is the number of distinct bins corresponding to the number of test cases, $p(x_i)$ represents the proportion of instances falling within the $i$-th category.
$J$ is bounded to $[0,1]$, and higher values of $J$ indicate more diverse and evenly distributed set of values.

\end{resq}

\begin{resq}[\rqTwo]
The scenario generation must explore a high-dimensional input space to identify critical scenarios. However, not all the explicit parameters defining such an input space might be relevant.
Therefore, we seek to understand whether and how fixing explicit parameters, i.e., reducing the complexity of the critical scenario identification problem, impacts (1) its effectiveness and (2) the variability of the generated critical scenarios.

\textbf{Metrics:} To answer \thisquestion, we use the same metrics of effectiveness and input parameter variability used in \prevquestion.
\end{resq}

\subsection{Experimental Setup}
To answer RQ1 and RQ2, we compare the results achieved by SBT falsification using the three variants of the highway cut-out scenario presented in Section~\ref{sec:approach} as input.
In all cases, i.e., \nondeterm, \determ, and \verydeterm, we use the same RSS specification and \texttt{ego}\ implementation.

For generating tests, i.e., the concrete scenarios executed by the driving simulators, we configured Molin et al.'s framework to use the three sampling algorithms introduced in Section~\ref{sec:background}, namely Halton, Cross-Entropy, and GLIS.
The GLIS sampler can be parametrized to control the exploration-vs-exploitation trade-off. In our evaluation, we used two opposite GLIS configurations: GLIS~Explore, the explorative version of GLIS, obtained by setting its hyperparameters to $\alpha=\delta=15$, and GLIS~Exploit, the exploitative version of GLIS, obtained by setting its hyperparameters to $\alpha=0.1$ and $\delta=0.5$. The latter configuration is the one we used to illustrate our approach in the previous section.

To compare the performance of the sampling algorithms, we followed the guidelines from Arcuri and Briand~\cite{ArcuriSTVR2014}.
We gave each algorithm the same (fixed) generation budget (i.e., $100$ simulations) and executed each algorithm $n=10$ times. We repeated this process for all three scenario variants; hence, we executed $120$ ($3 \times 4 \times 10$) runs of the SBT falsification in total.
Next, we assessed whether the difference among the results achieved by each algorithm for each variant was statistically significant using the Mann-Whitney U test (confidence value $0.05$). %
Finally, we assessed the strength of the significance using Vargha and Delaney's \Atwelve effect size.\footnote{\Atwelve takes a value between $0$ and $1$. If \Atwelve is greater than $0.5$, the first approach is better than the second; if \Atwelve is smaller than $0.5$, the second approach is better; otherwise, they are comparable.} For readability, we translate \Atwelve's values into labels using Kitchenham et al.'s classification~\cite{kitchenham2017robust}: {\it negligible}, ($\Atwelve \in (0. 5, 0.556)$), {\it small} ($\Atwelve \in [0.556, 0.638)$), {\it medium} ($\Atwelve \in [0.638, 0.714)$), and {\it large} ($\Atwelve \ge 0.714$). A similar classification exists when $\Atwelve < 0.5$, i.e., when the second approach is better.

We used a dedicated machine running a standard Ubuntu Linux distribution equipped with an NVIDIA RTX 3080 GPU, an 8-core Intel i7 processor, and 32\,GB RAM.
Since each experiment requires us to run $100$ simulations and running each simulation lasts about $10\,s$, our experiments took around $33.3\,h$ of computation time to complete.

\begin{figure*}[t]
\centering
\begin{minipage}[b]{.49\textwidth}
\centering
\includegraphics[width=\linewidth]{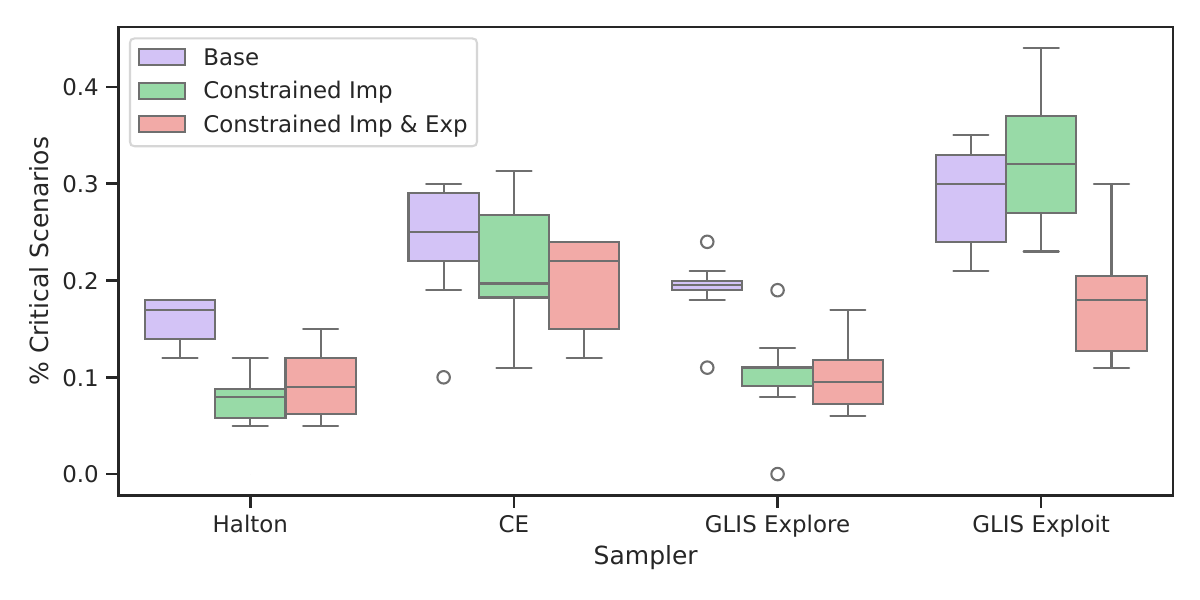}
\caption{Comparing samplers' critical scenario identification effectiveness}
\label{fig:effectiveness_comparison}
\end{minipage}\hfill%
\begin{minipage}[b]{.49\textwidth}
\includegraphics[width=\linewidth]{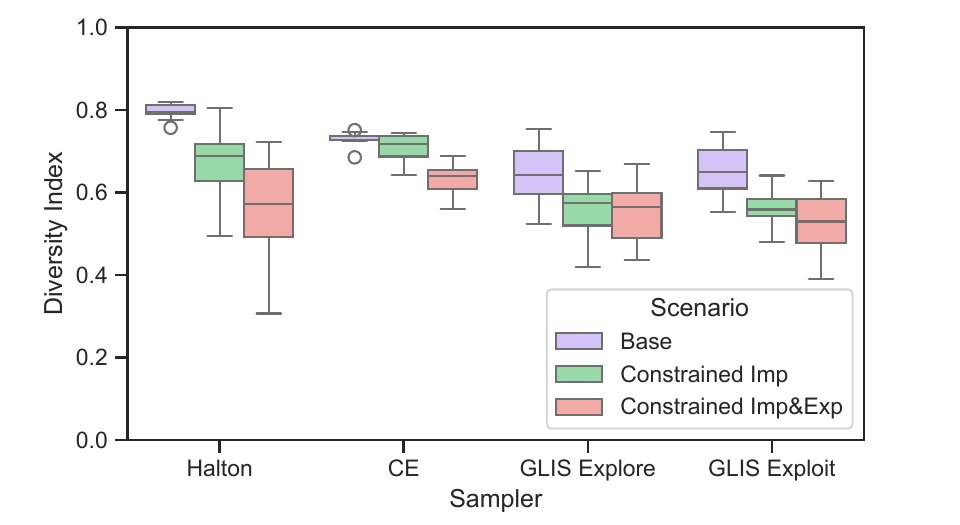}
\caption{Diversity index of input parameters that lead to critical scenarios.}
\label{fig:variability}

\end{minipage}
\end{figure*}

\subsection{RQ1: \rqOne}

The results on the effectiveness of the critical scenario identification are summarized in Fig.~\ref{fig:effectiveness_comparison}, which shows the ratio of critical scenarios (\emph{\% Critical Scenarios}) achieved by the various samplers (\emph{Sampler}) in the three considered scenario variants as boxplots.
From these results, we can make the following main observations comparing the results achieved by the samplers in \nondeterm (the purple, left-most box in each group) and \determ (the green, middle box in each group).
First, Halton (resp. GLIS~Explore) found around $16~\%$ (resp. $19~\%$) of critical scenarios in \nondeterm on average, significantly more than in \determ ($p < 0.05$, large effect-size).
Second, CE found around $24~\%$ of critical scenarios in \nondeterm on average and only marginally less in \determ ($p = 0.437$, small effect size); however, it found significantly more than Halton and GLIS~Explore in both scenario variants ($p < 0.05$, large effect-size).
Third, GLIS~Exploit showed the opposite result compared to the other samplers. It found about $34~\%$ of critical scenarios in \determ, slightly more than in \nondeterm ($p = 0.10$, large effect size).
Fourth, compared to all the other samplers, GLIS~Exploit found more critical scenarios in \nondeterm and \determ. 
In \determ, the difference compared to the other samplers is significant and remarkable ($p < 0.05$, large effect size); however, in \nondeterm, it is less prominent compared to CE ($p = 0.132$, medium effect size).
In light of these results, we can conclude that
\begin{tcolorbox}[size=title, colframe=white, width=1\linewidth, colback=gray!20]
Fixing high-impact implicit parameters \emph{limits} the effectiveness of more explorative algorithms, such as Halton and GLIS~Explore, which identify fewer critical scenarios. On the contrary, it \emph{benefits} exploitative algorithms, such as GLIS~Exploit, whose effectiveness increases.
\end{tcolorbox}
Fig.~\ref{fig:variability} shows how fixing high-impact implicit parameters affects the variability of the generated critical scenarios. First, we observe that the Halton sampler achieves the best variability in the original \nondeterm scenario. This is expected as the Halton sampler explores the input space pseudo-randomly. Second, fixing high-impact implicit parameters negatively affects the variability of the generated critical scenarios for all samplers, including Halton. This can be explained by the fact that in \determ we constrained the logical scenario in a way that clusters the potential critical scenarios in the parameter space. Nevertheless, we can observe that the gap in the variability of critical scenarios between the Halton sampler and the other samplers shrunk. This is especially evident for the Cross-Entropy sampler, which has an even better average variability of its critical scenarios compared to the Halton sampler.  Therefore, we can conclude that
\begin{tcolorbox}[size=title, colframe=white, width=1\linewidth, colback=gray!20]
Fixing high-impact implicit parameters \emph{negatively impacts} the diversity of the critical scenarios, i.e., the variability of the input parameters defining them. 
\end{tcolorbox}

\subsection{RQ2: \rqTwo}
From Fig.~\ref{fig:effectiveness_comparison}, we can make the following observations comparing the results achieved by the samplers in \verydeterm (the red, right-most box in each group) and \determ.
First, Halton improved only marginally ($p=0.23$, small effect size) in \verydeterm compared to \determ; hence, it still performed worse than \nondeterm ($p < 0.05$, large effect size).
Second, CE and GLIS~Explore were as effective in \verydeterm as in \determ ($p > 0.65$, negligible effect size).
Third, GLIS~Exploit's average effectiveness dropped from $34~\%$ to $17~\%$ 
in \verydeterm; hence, it performed remarkably worse than in \determ ($p<0.05$, large effect size).
Fourth, in \verydeterm, the exploitative algorithms (i.e., CE and GLIS~Exploit) performed comparably well, although CE was slightly more effective ($p=0.32$, small effect size) than GLIS~Exploit. Compared to the explorative algorithms (i.e., Halton and GLIS~Explore), the exploitative algorithms performed generally better ($p \leq 0.006$, large effect size).
Therefore, we can conclude that
\begin{tcolorbox}[size=title, colframe=white, width=1\linewidth, colback=gray!20]
Fixing low-impacting explicit parameters did not further diminish explorative algorithms' effectiveness. However, it significantly affected exploitative algorithms by over-constraining their search space. %
Nevertheless, the difference between the exploitative and explorative algorithms' effectiveness in \verydeterm remained significant, i.e., exploitative algorithms could identify more critical scenarios than explorative ones.
\end{tcolorbox}

Fig.~\ref{fig:variability} summarizes the results regarding the variability of the inputs that lead to critical scenarios.
We observe that fixing low-impacting explicit parameters on top of fixing implicit parameters further reduces the diversity of critical scenarios.
Additionally, we observe that constraining the logical scenario further significantly narrowed the difference in diversity between the different samplers.
To summarize,
\begin{tcolorbox}[size=title, colframe=white, width=1\linewidth, colback=gray!20]
Fixing low-impacting explicit parameters in addition to high-impact implicit parameters reduced the overall diversity of the generated critical scenarios and narrowed the gap between different samplers. However, it favored exploitative samplers that created more critical scenarios without paying the price of lower variability of input parameters. 
\end{tcolorbox}

\subsection{Threats to Validity}
We identified the following main threats that might affect the validity of our conclusions.

\paragraph{Internal Validity} In our experiments, we used a simple strategy for fixing parameter values to constants, which may affect the internal validity of the results. We tried to mitigate this risk by selecting arguably reasonable values for the parameters, i.e., we followed common sense whenever possible. We left a more systematic investigation of suitable methods for selecting parameter values for future work. 
We executed our experiments a limited number of times (i.e., $10$). Thus, the sampling strategies' inherent randomness might affect the validity of our conclusions. To mitigate this risk, we followed established guidelines and assessed whether the results were statistically significant. 

\paragraph{External Validity} Like many other evaluations, our experiments face a concern regarding the generalizability of the results concerning different sampling strategies and scenarios. To mitigate this risk, we (1) used three state-of-the-art sampling approaches and (2) chose a common---yet non-trivial--- driving scenario as our case study. We left the exploration of more logical scenarios as future work. 

\paragraph{Conclusion Validity} Driving simulators like CARLA are inherently stochastic~\cite{DBLP:conf/quatic/KlikovitsA21}. The randomness in their simulations can potentially introduce another dimension of uncertainty in our results.
We ran experiments that show that sometimes, this type of uncertainty can significantly impact the results. However, without changing the simulator to a deterministic one, we have no reasonable measure to control this randomness.
We minimized the impact of stochastic simulations by repeating the experiments multiple times.  
\section{Related Work}
\label{sec:related}

The design of scenarios at different levels of abstraction is a central topic in SBT, studied in the research community and addressed by standardization bodies.
The standardization organization ASAM, for instance, defines two scenario specification languages, OpenScenario~XML~\cite{os-xml} and OpenScenario~DSL~\cite{os-dsl}.
The former has an operational flavor, where rather concrete scenarios with limited parametrization are specified as sequences of synchronized maneuvers.
In contrast, OpenScenario~DSL provides a more abstract and declarative view of the scenarios, focusing more on what is the intended situation rather than how to implement it. 
Scenic~\cite{fremont2019scenic} is a domain-specific probabilistic programming language combining declarative and operational styles to express sophisticated parameterized scenarios, so called logical scenarios.
In this paper, we use Scenic to express our logical scenario.

The regulation UNECE R157 on Automated Lane-Keeping Systems~\cite{united2020alks} provides a set of common scenarios for safety validation using SBT (sudden deceleration, cut-in, and cut-out) and suggests suitable input parameters.
However, the appropriate ranges of these input parameters are not identified.
Tenbrock et al.~\cite{tenbrock2021} extracted decelerating and cut-in concrete scenarios from a highway dataset and analyzed appropriate ranges for relevant input parameters.
Muslim et al.~\cite{muslim2023cutout}, instead, studied cut-out scenarios.
However, in practice, SBT must deal with many more input parameters than the one identified by existing studies. These ``implicit" parameters are often randomized to avoid bias but introduce uncertainty that can significantly impact the outcome of CSI depending on the specifications~\cite{DBLP:conf/quatic/KlikovitsA21}.

A large part of the research on critical scenario identification focuses on black-box approaches that leverage metaheuristic optimization methods and ML-based algorithms to systematically sample scenario input space.
The most relevant methods considered for CSI have been summarized in a survey on black-box optimization methods used for safety validation of cyber-physical systems (CPS)~\cite{corso2021survey}. 
Bayesian optimization has been used to expose self-driving policies that increase the risk of collision in~\cite{abeysiri2019} and~\cite{schutt2022}.
A surrogate-based optimization method, GLIS~\cite{bemporad2020}, was applied to feedback-controlled systems for automated driving in~\cite{zhu2023} and scenario-based testing in~\cite{molin2023}. 
A genetic algorithm has been used to verify advanced driver-assistance systems in~\cite{kluck2019genetic}.
In~\cite{corso2019adaptive}, failure scenarios for autonomous systems were found with a reinforcement learning approach.
These works identify critical scenarios using a single requirement.
However, recent works also focus on CSI with multiple requirements using multi-armed bandit algorithms~\cite{peltomaki2022} and multi-objective optimization~\cite{nejati2023}.

\section{Conclusions} \label{sec:conclusion}

We proposed and evaluated a methodology to assess how parameter-induced uncertainty affects critical scenario identification. To illustrate the proposed approach, we considered variations of an exemplary ---yet non-trivial--- driving scenario (i.e., highway cut-out) involving three vehicles and a well-established criticality metric (i.e., RSS).
Our lessons-learned from the results can be summarized as: (i) controlling uncertainty from implicit parameters helps exploitative samplers, which can find more critical scenarios, and (ii) over-constraining explicit parameters can lead to an adverse effect, making it harder for samplers to find critical situations.
These observations help to streamline the ADS testing process by offering practical guidelines for scenario design.

In future work, we plan to apply our approach to other scenarios (e.g., emergency braking) and criticality metrics (e.g., time-to-collision) that are relevant to automated driving. Moreover, we will study the adequacy of the test generation algorithms considering various notions of coverage (e.g., input and output) and diversity. We see our testing approach as part of a broader top-down design process. We plan in particular to investigate how to integrate our method for collecting the necessary evidence for the safety assurance case.

\bibliographystyle{IEEEtran}
\bibliography{bibliography} %

\begin{thebibliography}{10}
\providecommand{\url}[1]{#1}
\csname url@samestyle\endcsname
\providecommand{\newblock}{\relax}
\providecommand{\bibinfo}[2]{#2}
\providecommand{\BIBentrySTDinterwordspacing}{\spaceskip=0pt\relax}
\providecommand{\BIBentryALTinterwordstretchfactor}{4}
\providecommand{\BIBentryALTinterwordspacing}{\spaceskip=\fontdimen2\font plus
\BIBentryALTinterwordstretchfactor\fontdimen3\font minus
  \fontdimen4\font\relax}
\providecommand{\BIBforeignlanguage}[2]{{%
\expandafter\ifx\csname l@#1\endcsname\relax
\typeout{** WARNING: IEEEtran.bst: No hyphenation pattern has been}%
\typeout{** loaded for the language `#1'. Using the pattern for}%
\typeout{** the default language instead.}%
\else
\language=\csname l@#1\endcsname
\fi
#2}}
\providecommand{\BIBdecl}{\relax}
\BIBdecl

\bibitem{kalra2016driving}
N.~Kalra and S.~M. Paddock, ``Driving to safety: How many miles of driving
  would it take to demonstrate autonomous vehicle reliability?''
  \emph{Transportation Research Part A: Policy and Practice}, vol.~94, pp.
  182--193, 2016.

\bibitem{pegasus2019}
H.~Winner, K.~Lemmer, T.~Form, and J.~Mazzega, \emph{PEGASUS—First Steps for
  the Safe Introduction of Automated Driving}, 01 2019, pp. 185--195.

\bibitem{DBLP:journals/jss/ZhangAY19}
\BIBentryALTinterwordspacing
M.~Zhang, S.~Ali, and T.~Yue, ``Uncertainty-wise test case generation and
  minimization for cyber-physical systems,'' \emph{J. Syst. Softw.}, vol. 153,
  pp. 1--21, 2019. [Online]. Available:
  \url{https://doi.org/10.1016/j.jss.2019.03.011}
\BIBentrySTDinterwordspacing

\bibitem{10.1007/BF01386213}
\BIBentryALTinterwordspacing
J.~H. Halton, ``On the efficiency of certain quasi-random sequences of points
  in evaluating multi-dimensional integrals,'' \emph{Numer. Math.}, vol.~2,
  no.~1, p. 84–90, Dec. 1960. [Online]. Available:
  \url{https://doi.org/10.1007/BF01386213}
\BIBentrySTDinterwordspacing

\bibitem{rubinstein1999cross}
R.~Rubinstein, ``The cross-entropy method for combinatorial and continuous
  optimization,'' \emph{Methodology and computing in applied probability},
  vol.~1, pp. 127--190, 1999.

\bibitem{Bem20}
A.~Bemporad, ``Global optimization via inverse distance weighting and radial
  basis functions,'' \emph{Computational Optimization and Applications},
  vol.~77, pp. 571--595, 2020, code available at
  \url{http://cse.lab.imtlucca.it/~bemporad/glis}.

\bibitem{menzel2018}
\BIBentryALTinterwordspacing
T.~Menzel, G.~Bagschik, and M.~Maurer, ``Scenarios for development, test and
  validation of automated vehicles,'' in \emph{2018 {IEEE} Intelligent Vehicles
  Symposium, {IV} 2018, Changshu, Suzhou, China, June 26-30, 2018}.\hskip 1em
  plus 0.5em minus 0.4em\relax {IEEE}, 2018, pp. 1821--1827. [Online].
  Available: \url{https://doi.org/10.1109/IVS.2018.8500406}
\BIBentrySTDinterwordspacing

\bibitem{DBLP:journals/access/NeurohrWBBEG21}
\BIBentryALTinterwordspacing
C.~Neurohr, L.~Westhofen, M.~Butz, M.~Bollmann, U.~Eberle, and R.~Galbas,
  ``Criticality analysis for the verification and validation of automated
  vehicles,'' \emph{{IEEE} Access}, vol.~9, pp. 18\,016--18\,041, 2021.
  [Online]. Available: \url{https://doi.org/10.1109/ACCESS.2021.3053159}
\BIBentrySTDinterwordspacing

\bibitem{verifai-cav19}
T.~Dreossi, D.~J. Fremont, S.~Ghosh, E.~Kim, H.~Ravanbakhsh,
  M.~Vazquez{-}Chanlatte, and S.~A. Seshia, ``{VerifAI:} {A} toolkit for the
  formal design and analysis of artificial intelligence-based systems,'' in
  \emph{31st International Conference on Computer Aided Verification (CAV)},
  Jul. 2019.

\bibitem{molin2023}
A.~Molin, E.~A. Aguilar, D.~Ni{\v{c}}kovi{\'c}, M.~Zhu, A.~Bemporad, and
  H.~Esen, ``Specification-guided critical scenario identification for
  automated driving,'' in \emph{International Symposium on Formal
  Methods}.\hskip 1em plus 0.5em minus 0.4em\relax Springer, 2023, pp.
  610--621.

\bibitem{dreossi2019verifai}
T.~Dreossi, D.~J. Fremont, S.~Ghosh, E.~Kim, H.~Ravanbakhsh,
  M.~Vazquez-Chanlatte, and S.~A. Seshia, ``Verifai: A toolkit for the formal
  design and analysis of artificial intelligence-based systems,'' in
  \emph{International Conference on Computer Aided Verification}.\hskip 1em
  plus 0.5em minus 0.4em\relax Springer, 2019, pp. 432--442.

\bibitem{abbas2013}
H.~Abbas, G.~Fainekos, S.~Sankaranarayanan, F.~Ivan{\v{c}}i{\'c}, and A.~Gupta,
  ``Probabilistic temporal logic falsification of cyber-physical systems,''
  \emph{ACM Transactions on Embedded Computing Systems (TECS)}, vol.~12,
  no.~2s, pp. 1--30, 2013.

\bibitem{fremont2019scenic}
D.~J. Fremont, T.~Dreossi, S.~Ghosh, X.~Yue, A.~L. Sangiovanni-Vincentelli, and
  S.~A. Seshia, ``Scenic: a language for scenario specification and scene
  generation,'' in \emph{Proceedings of the 40th ACM SIGPLAN conference on
  programming language design and implementation}, 2019, pp. 63--78.

\bibitem{DBLP:conf/formats/MalerN04}
\BIBentryALTinterwordspacing
O.~Maler and D.~Nickovic, ``Monitoring temporal properties of continuous
  signals,'' in \emph{Formal Techniques, Modelling and Analysis of Timed and
  Fault-Tolerant Systems, Joint International Conferences on Formal Modelling
  and Analysis of Timed Systems, {FORMATS} 2004 and Formal Techniques in
  Real-Time and Fault-Tolerant Systems, {FTRTFT} 2004, Grenoble, France,
  September 22-24, 2004, Proceedings}, ser. Lecture Notes in Computer Science,
  Y.~Lakhnech and S.~Yovine, Eds., vol. 3253.\hskip 1em plus 0.5em minus
  0.4em\relax Springer, 2004, pp. 152--166. [Online]. Available:
  \url{https://doi.org/10.1007/978-3-540-30206-3\_12}
\BIBentrySTDinterwordspacing

\bibitem{Dosovitskiy17}
A.~Dosovitskiy, G.~Ros, F.~Codevilla, A.~Lopez, and V.~Koltun, ``{CARLA}: {An}
  open urban driving simulator,'' in \emph{Proceedings of the 1st Annual
  Conference on Robot Learning}, 2017, pp. 1--16.

\bibitem{nivckovic2020rtamt}
D.~Ni{\v{c}}kovi{\'c} and T.~Yamaguchi, ``Rtamt: Online robustness monitors
  from stl,'' in \emph{International Symposium on Automated Technology for
  Verification and Analysis}.\hskip 1em plus 0.5em minus 0.4em\relax Springer,
  2020, pp. 564--571.

\bibitem{bemporad2020}
A.~Bemporad, ``Global optimization via inverse distance weighting and radial
  basis functions,'' \emph{Computational Optimization and Applications},
  vol.~77, no.~2, pp. 571--595, 2020.

\bibitem{quinlan1986induction}
J.~R. Quinlan, ``Induction of decision trees,'' \emph{Machine learning},
  vol.~1, pp. 81--106, 1986.

\bibitem{kitts1997regression}
B.~Kitts, ``Regression trees,'' Technical Report, http://www. appliedaisystems.
  com/papers/RegressionTrees. d oc, Tech. Rep., 1997.

\bibitem{fraser1986independent}
A.~M. Fraser and H.~L. Swinney, ``Independent coordinates for strange
  attractors from mutual information,'' \emph{Physical review A}, vol.~33,
  no.~2, p. 1134, 1986.

\bibitem{darbellay1999estimation}
G.~A. Darbellay and I.~Vajda, ``Estimation of the information by an adaptive
  partitioning of the observation space,'' \emph{IEEE Transactions on
  Information Theory}, vol.~45, no.~4, pp. 1315--1321, 1999.

\bibitem{grassberger1988finite}
P.~Grassberger, ``Finite sample corrections to entropy and dimension
  estimates,'' \emph{Physics Letters A}, vol. 128, no. 6-7, pp. 369--373, 1988.

\bibitem{moon1995estimation}
Y.-I. Moon, B.~Rajagopalan, and U.~Lall, ``Estimation of mutual information
  using kernel density estimators,'' \emph{Physical Review E}, vol.~52, no.~3,
  p. 2318, 1995.

\bibitem{steuer2002mutual}
R.~Steuer, J.~Kurths, C.~O. Daub, J.~Weise, and J.~Selbig, ``The mutual
  information: detecting and evaluating dependencies between variables,''
  \emph{Bioinformatics}, vol.~18, no. suppl\_2, pp. S231--S240, 2002.

\bibitem{kraskov2004estimating}
A.~Kraskov, H.~St{\"o}gbauer, and P.~Grassberger, ``Estimating mutual
  information,'' \emph{Physical review E}, vol.~69, no.~6, p. 066138, 2004.

\bibitem{ross2014mutual}
B.~C. Ross, ``Mutual information between discrete and continuous data sets,''
  \emph{PloS one}, vol.~9, no.~2, p. e87357, 2014.

\bibitem{united2020alks}
{United Nations Economic Commission for Europe (UNECE)}, ``Proposal for a new
  un regulation on uniform provisions concerning the approval of vehicles with
  regards to automated lane keeping system,'' 2020.

\bibitem{shalev2017}
S.~Shalev-Shwartz, S.~Shammah, and A.~Shashua, ``On a formal model of safe and
  scalable self-driving cars,'' \emph{arXiv preprint arXiv:1708.06374}, 2017.

\bibitem{Arechiga2019}
N.~Arechiga, ``Specifying safety of autonomous vehicles in signal temporal
  logic,'' in \emph{2019 IEEE Intelligent Vehicles Symposium (IV)}.\hskip 1em
  plus 0.5em minus 0.4em\relax IEEE, 2019, pp. 58--63.

\bibitem{hekmatnejad2019}
M.~Hekmatnejad, S.~Yaghoubi, A.~Dokhanchi, H.~B. Amor, A.~Shrivastava,
  L.~Karam, and G.~Fainekos, ``Encoding and monitoring responsibility sensitive
  safety rules for automated vehicles in signal temporal logic,'' in
  \emph{Proceedings of the 17th ACM-IEEE International Conference on Formal
  Methods and Models for System Design}, 2019, pp. 1--11.

\bibitem{inselberg1990parallel}
A.~Inselberg and B.~Dimsdale, ``Parallel coordinates: a tool for visualizing
  multi-dimensional geometry,'' in \emph{Proceedings of the first IEEE
  conference on visualization: visualization90}.\hskip 1em plus 0.5em minus
  0.4em\relax IEEE, 1990, pp. 361--378.

\bibitem{heinrich2013state}
J.~Heinrich and D.~Weiskopf, ``State of the art of parallel coordinates.''
  \emph{Eurographics (state of the art reports)}, pp. 95--116, 2013.

\bibitem{magurran2003measuring}
A.~E. Magurran, \emph{Measuring biological diversity}.\hskip 1em plus 0.5em
  minus 0.4em\relax John Wiley \& Sons, 2003.

\bibitem{ArcuriSTVR2014}
\BIBentryALTinterwordspacing
A.~Arcuri and L.~Briand, ``A hitchhiker's guide to statistical tests for
  assessing randomized algorithms in software engineering,'' \emph{Software
  Testing, Verification and Reliability}, vol.~24, no.~3, pp. 219--250, 2014.
  [Online]. Available:
  \url{https://onlinelibrary.wiley.com/doi/abs/10.1002/stvr.1486}
\BIBentrySTDinterwordspacing

\bibitem{kitchenham2017robust}
\BIBentryALTinterwordspacing
B.~Kitchenham, L.~Madeyski, D.~Budgen, J.~Keung, P.~Brereton, S.~Charters,
  S.~Gibbs, and A.~Pohthong, ``Robust statistical methods for empirical
  software engineering,'' \emph{Empirical Softw. Engg.}, vol.~22, no.~2, pp.
  579--630, apr 2017. [Online]. Available:
  \url{https://doi.org/10.1007/s10664-016-9437-5}
\BIBentrySTDinterwordspacing

\bibitem{DBLP:conf/quatic/KlikovitsA21}
\BIBentryALTinterwordspacing
S.~Klikovits and P.~Arcaini, ``Knn-averaging for noisy multi-objective
  optimisation,'' in \emph{Quality of Information and Communications Technology
  - 14th International Conference, {QUATIC} 2021, Algarve, Portugal, September
  8-11, 2021, Proceedings}, ser. Communications in Computer and Information
  Science, A.~C.~R. Paiva, A.~R. Cavalli, P.~V. Martins, and
  R.~P{\'{e}}rez{-}Castillo, Eds., vol. 1439.\hskip 1em plus 0.5em minus
  0.4em\relax Springer, 2021, pp. 503--518. [Online]. Available:
  \url{https://doi.org/10.1007/978-3-030-85347-1\_36}
\BIBentrySTDinterwordspacing

\bibitem{os-xml}
``{ASAM OpenSCENARIO® XML BS 1.3.0 Specification},'' Association for
  Standardization of Automation and Measuring Systems, Standard, 2024.

\bibitem{os-dsl}
``{ASAM OpenSCENARIO® DSL BS 2.1.0 Specification},'' Association for
  Standardization of Automation and Measuring Systems, Standard, 2024.

\bibitem{tenbrock2021}
A.~Tenbrock, A.~K{\"o}nig, T.~Keutgens, and H.~Weber, ``The conscend dataset:
  Concrete scenarios from the highd dataset according to alks regulation unece
  r157 in openx,'' in \emph{2021 IEEE Intelligent Vehicles Symposium Workshops
  (IV Workshops)}.\hskip 1em plus 0.5em minus 0.4em\relax IEEE, 2021, pp.
  174--181.

\bibitem{muslim2023cutout}
H.~Muslim, S.~Endo, H.~Imanaga, S.~Kitajima, N.~Uchida, E.~Kitahara, K.~Ozawa,
  H.~Sato, and H.~Nakamura, ``Cut-out scenario generation with reasonability
  foreseeable parameter range from real highway dataset for autonomous vehicle
  assessment,'' \emph{IEEE Access}, 2023.

\bibitem{corso2021survey}
A.~Corso, R.~Moss, M.~Koren, R.~Lee, and M.~Kochenderfer, ``A survey of
  algorithms for black-box safety validation of cyber-physical systems,''
  \emph{Journal of Artificial Intelligence Research}, vol.~72, pp. 377--428,
  2021.

\bibitem{abeysiri2019}
Y.~Abeysirigoonawardena, F.~Shkurti, and G.~Dudek, ``Generating adversarial
  driving scenarios in high-fidelity simulators,'' in \emph{2019 International
  Conference on Robotics and Automation (ICRA)}.\hskip 1em plus 0.5em minus
  0.4em\relax IEEE, 2019, pp. 8271--8277.

\bibitem{schutt2022}
B.~Sch{\"u}tt, M.~Heinrich, S.~Marahrens, J.~Z{\"o}llner, and E.~Sax, ``An
  application of scenario exploration to find new scenarios for the development
  and testing of automated driving systems in urban scenarios,'' in
  \emph{Proceedings of the 8th International Conference on Vehicle Technology
  and Intelligent Transport Systems}.\hskip 1em plus 0.5em minus 0.4em\relax
  SCITEPRESS-Science and Technology Publications, 2022.

\bibitem{zhu2023}
M.~Zhu, A.~Bemporad, M.~Kneissl, and H.~Esen, ``Learning critical scenarios in
  feedback control systems for automated driving,'' in \emph{2023 IEEE 26th
  International Conference on Intelligent Transportation Systems (ITSC)}.\hskip
  1em plus 0.5em minus 0.4em\relax IEEE, 2023, pp. 321--328.

\bibitem{kluck2019genetic}
F.~Kl{\"u}ck, M.~Zimmermann, F.~Wotawa, and M.~Nica, ``Genetic algorithm-based
  test parameter optimization for adas system testing,'' in \emph{2019 IEEE
  19th International Conference on Software Quality, Reliability and Security
  (QRS)}.\hskip 1em plus 0.5em minus 0.4em\relax IEEE, 2019, pp. 418--425.

\bibitem{corso2019adaptive}
A.~Corso, P.~Du, K.~Driggs-Campbell, and M.~J. Kochenderfer, ``Adaptive stress
  testing with reward augmentation for autonomous vehicle validation,'' in
  \emph{2019 IEEE Intelligent Transportation Systems Conference (ITSC)}.\hskip
  1em plus 0.5em minus 0.4em\relax IEEE, 2019, pp. 163--168.

\bibitem{peltomaki2022}
J.~Peltom{\"a}ki and I.~Porres, ``Falsification of multiple requirements for
  cyber-physical systems using online generative adversarial networks and
  multi-armed bandits,'' in \emph{2022 IEEE International Conference on
  Software Testing, Verification and Validation Workshops (ICSTW)}.\hskip 1em
  plus 0.5em minus 0.4em\relax IEEE, 2022, pp. 21--28.

\bibitem{nejati2023}
S.~Nejati, L.~Sorokin, D.~Safin, F.~Formica, M.~M. Mahboob, and C.~Menghi,
  ``Reflections on surrogate-assisted search-based testing: A taxonomy and two
  replication studies based on industrial adas and simulink models,''
  \emph{Information and Software Technology}, vol. 163, p. 107286, 2023.

\end{thebibliography}

\end{document}